\documentclass[11pt]{article}
\usepackage[T1]{fontenc}
\usepackage{lmodern}
\usepackage[margin=0.90in]{geometry}
\usepackage{amsmath,amssymb}
\usepackage{graphicx,booktabs,placeins,float}
\usepackage[numbers,square,sort&compress]{natbib}
\usepackage[hidelinks]{hyperref}
\graphicspath{{figures/}}

\title{Coupled Nucleon Transport and Normalization-Dependent Multimessenger Emission in Compact Seyfert Coronae}
\author{Peng-Fei Yin \\[0.5em]
  \small State Key Laboratory of Particle Astrophysics, Institute of High Energy Physics, \\ \small Chinese Academy of Science, Beijing 100049, China}
\date{}
\newcommand{\dd}{\mathrm{d}}
\newcommand{\unit}[1]{\,\mathrm{#1}}
\newcommand{\Pch}{P_{\mathrm{ch}}}
\newcommand{\Pnuc}{P_{\mathrm{nuc}}}
\newcommand{\Pth}{P_{\mathrm{th}}}

\begin{document}
\maketitle

\begin{abstract}
Photomeson interactions in compact coronae of Seyfert galaxies can efficiently convert accelerated protons into neutrons, which may escape before returning to the charged population. We investigate how neutron escape affects neutrino and cascade photon emission from NGC 1068 by comparing coupled nucleon transport with the continuous-energy-loss (CEL) approximation. In both calculations, we solve for the particle distributions and the electromagnetic cascade self-consistently. Separate controlled tests with a fixed photon field identify neutron escape as the main cause of charged nucleon depletion near the spectral peak in the fiducial model. At fixed seed injection, the full transport calculation yields 1.5--15 TeV neutrino and 0.1--100 MeV cascade photon energy fluxes of 0.11 and 0.09 times the CEL predictions, respectively. Matching the pressure of the charged nucleons to the CEL value requires an enhancement factor of 10.8 in the seed injection rate and brings the flux ratios to 1.2 and 0.9. Matching the charged pressure also generally improves agreement with CEL across the other coronal models and Seyfert galaxies considered, although the residual differences depend on the source and energy band. Our results therefore indicate that CEL can provide useful estimates of neutrino and cascade photon emission at matched charged pressure in the models considered. We also find that feedback from cascade photons may substantially modify both the proton and neutrino spectra when external soft photons are scarce at the relevant energies.
\end{abstract}

\section{Introduction}
\label{sec:intro}

The IceCube Collaboration has reported evidence for high-energy neutrino emission from the nearby Seyfert galaxy NGC~1068 at a post-trial significance of $4.2\sigma$ \citep{IceCube:2022der}. Subsequent IceCube searches have found hints of neutrino emission from other Seyfert galaxies, such as NGC~4151 and CGCG~420-015 \citep{IceCube:2024ayt,IceCube:2024dou}. A separate search found $3\sigma$ evidence for a collective neutrino signal from a sample of 14 southern Seyfert galaxies \citep{IceCube:2026pvi}. Hot, magnetized coronae surrounding accreting supermassive black holes \citep{Miller:1999ix,Merloni:2000gs,Liu:2002ts,Blackman:2009fi,Jiang:2014wga} have been proposed as potential sources of these high-energy neutrinos \citep{Inoue:2019fil,Murase:2019vdl,Murase:2022dog}. Recent X-ray spectroscopic and polarimetric observations have constrained the physical properties and geometry of hot Seyfert coronae \citep{Pal:2023bab,Gianolli:2023zji,Gianolli:2024qey}. Millimeter and submillimeter observations of NGC~1068 reveal a spectral excess consistent with synchrotron emission from a magnetized corona containing nonthermal electrons \citep{Mutie:2025}. If protons are also accelerated in these regions, they can interact with dense gas and radiation fields through inelastic $pp$ interactions and photomeson production, producing pions that decay into neutrinos and electromagnetic particles. The latter induce electromagnetic cascades that redistribute the injection energy over a broad photon energy range \citep{Inoue:2019yfs,Murase:2019vdl,Das:2024vug}.

Several theoretical studies have explored neutrino production in Seyfert coronae, particularly in NGC~1068 \citep{Inoue:2019fil,Inoue:2019yfs,Murase:2019vdl,Kheirandish:2021wkm,Murase:2022dog,Fiorillo:2023dts,Das:2024vug,Fiorillo:2024akm,Wang:2025aov}. These models invoke particle acceleration by shocks \citep{Inoue:2019fil,Inoue:2019yfs}, magnetohydrodynamic turbulence \citep{Murase:2019vdl}, or magnetic reconnection \citep{Fiorillo:2023dts}. In particular, Ref.~\citep{Inoue:2019fil} studied MeV gamma rays and high-energy neutrinos from shock-accelerated cosmic rays (CRs), while Ref.~\citep{Murase:2019vdl} developed a turbulent-corona model with stochastic acceleration. Subsequent studies suggested that compact emission regions can accommodate the neutrino signal from NGC~1068 while satisfying constraints imposed by the accompanying electromagnetic emission \citep{Murase:2022dog,Das:2024vug}. More recently, the coronal scenario has been revisited in the context of the all-sky neutrino spectrum and extended to larger samples of X-ray bright Seyfert galaxies \citep{Murase:2026hrz,Mukhopadhyay:2026fgf}.

An important ingredient in these models is the transport of accelerated protons through the corona. Previous calculations have often adopted the continuous-energy-loss (CEL) approximation to treat photomeson interactions \citep{Murase:2019vdl,Murase:2026hrz}. In this approximation, a proton loses energy continuously and remains in the accelerated population. However, an individual photomeson interaction can convert a proton into a neutron. Neutrons may either convert back into protons or escape ballistically from the corona. As a result, photomeson interactions can influence not only the energy distribution of the nucleons but also the population of charged nucleons available for acceleration. This distinction may become particularly relevant in compact coronae, where neutron escape can compete with the replenishment of the accelerated proton population.

Ref.~\citep{Yuan:2026fte} considered neutron escape in a nuclear-cascade calculation for Seyfert coronae. However, secondary nucleons are not coupled back to the stochastic acceleration in that study. Ref.~\citep{Ambrosone:2026sgi} coupled proton--neutron transport to stochastic acceleration and showed that neutron escape can significantly affect both the proton and neutrino spectra. Their calculations used prescribed photon fields without cascade feedback. In comparing transport prescriptions, they fixed the steady-state proton energy density in the turbulent corona and the injected proton power in the magnetic reconnection model.

Neutron production and escape can change both the rates of subsequent hadronic interactions and the spectra of their products. How strongly these changes affect neutrino and cascade photon emission depends on the normalization of the accelerated nucleon population. The choice between fixing the seed injection and fixing the charged pressure reflects different physical assumptions \citep{Murase:2019vdl,Kheirandish:2021wkm}. Fixing the seed injection corresponds to assuming that a fixed fraction of the coronal power, with the intrinsic X-ray luminosity providing a reference, is injected into seed protons available for acceleration. Matching the charged pressure sets the ratio of the nonthermal charged nucleon pressure to the thermal gas pressure in the corona. Neither the seed injection rate nor this pressure ratio is precisely known a priori. Consequently, the CR normalization cannot be determined from the transport calculation alone but must be constrained by the source model and observations of neutrino and photon emission. 

In this paper, we apply both normalization prescriptions to the same stochastic acceleration model and compare the neutrino and escaping cascade photon spectra predicted by the full transport and CEL calculations. In both the CEL and full transport calculations, we solve the nucleon and electron-photon cascade equations self-consistently, including feedback from cascade photons on nucleon interactions. In separate controlled tests with a fixed photon field, we vary the fraction of neutrons that immediately return to the charged population to distinguish the effects of discrete energy redistribution from those of neutron escape. We also examine the effects of varying the coronal parameters, cascade feedback, and nucleon reinjection prescriptions, and extend the analysis to nine additional Seyfert galaxies. These comparisons illustrate the extent to which the CEL approximation can reproduce neutrino and cascade photon observables with matched charged pressure in the models considered.

This paper is organized as follows. Section~\ref{sec:method} describes the coronal model and transport equations. Section~\ref{sec:results} presents the neutron return and escape tests and compares the two transport treatments under different normalizations. Section~\ref{sec:discussion} examines coronal parameters, secondary cooling, and nucleon reinjection, and compares our results with previous work. Section~\ref{sec:conclusion} summarizes our results. Appendix~\ref{app:survey} extends the analysis to nine other Seyfert galaxies.

\section{Model and Transport Equations}
\label{sec:method}

\subsection{NGC 1068 benchmark}

In this study, we adopt the magnetically powered disk-corona model given by Refs.~\citep{Murase:2019vdl,Kheirandish:2021wkm,Murase:2026hrz}. An optically thick accretion disk supplies optical and ultraviolet photons \citep{Shakura:1972te}. Magnetic dissipation heats the corona above and below the disk \citep{Haardt:1991tp,Merloni:2000gs}. The corona is modeled as a single region of radius $R$, scale height $H=R/\sqrt{3}$, and volume $V=2\pi R^2H$, where $R$ is expressed in units of the Schwarzschild radius $R_{\rm S}=2GM_{\rm BH}/c^2$. We adopt $M_{\rm BH}=6.0\times10^6\,M_\odot$ for NGC~1068, following the distance rescaling of the original maser dynamical mass \citep{Lodato:2002cv,Mukhopadhyay:2026fgf}. We assume a two-temperature plasma \citep{DiMatteo:1997cy,Murase:2019vdl}. For ionized hydrogen we set the gas density by $n_{\rm gas}=\tau_{\rm T}/(\sigma_{\rm T}H)$, with Thomson optical depth $\tau_{\rm T}\simeq0.325$ in Model~A and Thomson cross section $\sigma_{\rm T}$. The thermal pressure $\Pth$ is evaluated using the proton virial temperature $k_{\rm B}T_p=GM_{\rm BH}m_p/(3R)$, and the magnetic field strength is determined by the plasma parameter $\beta=\Pth/(B^2/8\pi)$.

Thermal electrons in the corona Comptonize disk photons to produce the X-ray continuum \citep{Haardt:1991tp}. We adopt an isotropic external photon field comprising the disk and coronal components and take the larger of their spectral luminosities at each photon energy \citep{Murase:2019vdl,Murase:AGNCorona}. For NGC~1068, we use the intrinsic 2--10~keV flux inferred from \textit{NuSTAR} observations and the Cepheid distance to derive the luminosity $L_X$ in this band \citep{Marinucci:2015fqo,Markham:2026cepheid}. We adopt the X-ray spectral index $\Gamma_X=2.1$ from the nearby-source benchmark \citep{Mukhopadhyay:2026fgf}. The disk and coronal spectral cutoffs follow the adopted bolometric correction and Eddington-ratio prescription \citep{Murase:2019vdl,Murase:2026hrz}. This prescription is based on quasar bolometric corrections and \textit{Swift}/BAT spectral measurements \citep{Hopkins:2006fq,Ricci:2017dhj}.

\begin{table}[htbp]
\centering
\caption{Fiducial parameters of Model~A for NGC~1068. The black hole mass, X-ray luminosity, and distance are based on maser measurements, \textit{NuSTAR} spectroscopy, and Cepheid observations, respectively \citep{Lodato:2002cv,Marinucci:2015fqo,Markham:2026cepheid,Mukhopadhyay:2026fgf}. The coronal and transport scalings follow the magnetically powered corona model \citep{Murase:2019vdl,Murase:2026hrz}. Derived quantities are evaluated for the source-specific geometry considered here.}
\label{tab:params}
\small
\begin{tabular}{@{}lll@{}}
\toprule
Quantity & Symbol & Value\\
\midrule
Black hole mass & $M_{\rm BH}$ & $6\times10^6\,M_\odot$\\
Distance & $d$ & $10.7\unit{Mpc}$\\
Intrinsic 2--10 keV luminosity & $L_X$ & $3.86\times10^{43}\unit{erg\,s^{-1}}$\\
Coronal radius and scale height & $R,\ H$ & $3R_{\rm S},\ R/\sqrt{3}$\\
Computational volume & $V$ & $5.45\times10^{38}\unit{cm^3}$\\
Gas proton density & $n_{\rm gas}$ & $1.59\times10^{11}\unit{cm^{-3}}$\\
Thomson optical depth & $\tau_{\rm T}$ & $0.325$\\
Magnetic field & $B$ & $1.83\times10^4\unit{G}$\\
Thermal pressure and plasma beta & $\Pth,\ \beta$ & $1.33\times10^7\unit{erg\,cm^{-3}},\ 1 $\\
X-ray index and cutoff & $\Gamma_X,\ \epsilon_{X,\rm cut}$ & $2.1,\ 131.25\unit{keV}$\\
Disk spectral cutoff & $\epsilon_{\rm disk,cut}$ & $75.6\unit{eV}$\\
Turbulence index and acceleration parameter & $q,\ \eta_{\rm tur}$ & $5/3,\ 10 $\\
Advection and neutral escape times & $t_{\rm fall},\ t_{n,\rm esc}$ & $4.34\times10^3\unit{s},\ 169\unit{s}$\\
Seed energy and reference injection fraction & $E_{\rm inj},\ f_{\rm inj,0}$ & $1\unit{TeV},\ 5\times10^{-5}$\\
\bottomrule
\end{tabular}
\end{table}

Magnetic turbulence stochastically accelerates charged nucleons through energy diffusion. The turbulence index $q$ determines the energy dependence of the acceleration timescale, while $\eta_{\rm tur}$ sets its normalization for a given magnetic field and coronal geometry \citep{Stawarz:2008sp,Murase:2019vdl}. The residence time of charged nucleons in the corona is limited by advection with the accreting plasma and spatial diffusion across the corona \citep{Murase:2019vdl,Murase:2026hrz}. Neutral nucleons escape ballistically on the light-crossing time of the corona because they are not magnetically confined. Interactions and decay provide pathways by which neutral nucleons can return to the charged population.

We adapt three coronal models from Ref.~\citep{Murase:2026hrz}. For all three, we use the same values of $M_{\rm BH}$, $d$, $L_X$, and $\Gamma_X$ for NGC~1068. Table~\ref{tab:params} summarizes the fiducial Model~A, which uses Kolmogorov turbulence ($q=5/3$). Model~B retains the values of $R$, $q$, and $\beta$ used in Model~A but increases $\eta_{\rm tur}$ from 10 to 20, slowing stochastic acceleration. Model~C adopts $R=10R_{\rm S}$, $\beta=0.01$, $q=2$, and $\eta_{\rm tur}=15$. The reference seed-injection fractions $f_{\rm inj,0}$ for Models~B and~C are $8.8\times10^{-5}$ and $2.5\times10^{-4}$, respectively \citep{Murase:2026hrz}.

\subsection{Nucleon transport}

We extend the isotropic Fokker--Planck description of proton transport \citep{Stawarz:2008sp,Murase:2019vdl,Murase:2026hrz} to a system of coupled nucleon species. For each species $a$, the transport equation reads
\begin{align}
\frac{\partial N_a}{\partial t}
 &= Q_a
 +\frac{\partial}{\partial E}
   \left[D_{EE,a}\frac{\partial N_a}{\partial E}
         +\left(b_a-\frac{2D_{EE,a}}{E}\right)N_a\right]
 -\Gamma_{a,\rm esc}N_a \notag\\
 &\quad-\sum_r\Gamma^r_a N_a
 +\sum_{b,r}\int_{E_{\min}}^{E_{\max}}
       K^r_{a\leftarrow b}(E,E')N_b(E',t)\,\dd E',
\label{eq:transport}
\end{align}
where $N_a(E,t)$ is the differential number density in $\mathrm{GeV^{-1} \, cm^{-3}}$ for species $a\in\{p,n,\bar p,\bar n\}$, $D_{EE,a}$ is the energy diffusion coefficient, and $b_a=-\dot E_{{\rm cont},a}$ is the continuous energy-loss rate. We inject monoenergetic seed protons of energy $E_{\rm inj}$ uniformly throughout the coronal volume, with source term \citep{Murase:2019vdl}
\begin{equation*}
Q_p(E)= \frac{f_{\rm inj}L_X}{V E_{\rm inj}}\,
        \delta(E-E_{\rm inj}),
\end{equation*}
where $\delta(E-E_{\rm inj})$ is the Dirac delta function and the seed term vanishes for the other nucleon species. The dimensionless fraction $f_{\rm inj}=L_{\rm seed}/L_X$ determines the seed injection power $L_{\rm seed}$ relative to the intrinsic 2--10~keV X-ray luminosity $L_X$. The total seed injection rate is $\dot N_{\rm seed}=f_{\rm inj}L_X/E_{\rm inj}$.

We solve the steady-state equation with $\partial N_a/\partial t=0$ on a grid of 600 points uniformly spaced in $\xi=\ln(E/\mathrm{GeV})$, spanning total nucleon energies from $2\unit{GeV}$ to $10^9\unit{GeV}$. We apply the Chang--Cooper scheme to the continuous transport terms for $u_a=EN_a$, the number density per unit $\ln E$, and impose zero particle flux in energy space at both boundaries for these terms \citep{ChangCooper1970}. The acceleration timescale of charged nucleons is given by \citep{Stawarz:2008sp,Murase:2019vdl}
\begin{equation}
t_{\rm acc}=\eta_{\rm tur}\left(\frac{c}{V_A}\right)^2
 \frac{H}{c}\left(\frac{r_L}{H}\right)^{2-q},
\end{equation}
where $r_L=E/(eB)$ is the ultrarelativistic gyroradius. We use the Alfv\'en speed $V_A=c\sqrt{\sigma/(1+\sigma)}$ with magnetization $\sigma=B^2/[4\pi n_{\rm gas}(m_p+m_e)c^2]$ \citep{Murase:2026hrz}. For charged nucleons, $D_{EE,a}=E^2/t_{\rm acc}$. The escape rate of charged nucleons is given by
\begin{equation}
\Gamma_{a,\rm esc}=\frac{1}{t_{\rm fall}}+\frac{D_{RR}}{H^2} = \frac{1}{t_{\rm esc}},
\end{equation}
where $t_{\rm fall}=R/(\alpha v_K)$ is the infall time, $v_K=\sqrt{GM_{\rm BH}/R}$, $\alpha=0.1$ is the adopted viscosity parameter \citep{Shakura:1972te,Murase:2019vdl}, $D_{RR}$ is the spatial diffusion coefficient, and $t_{\rm esc}$ is the effective escape timescale of charged nucleons. We take \citep{Murase:2026hrz}
\begin{equation}
D_{RR}=\frac{cH}{\eta_{\rm diff}}
\max\!\left[\left(\frac{6r_L}{H}\right)^{1/2},
            \left(\frac{6r_L}{H}\right)^{2-q}\right],
\end{equation}
where $\eta_{\rm diff}=16/\eta_{\rm tur}$ for Models~A and~B and $\eta_{\rm diff}=40$ for Model~C. For neutral nucleons, $D_{EE,a}=b_a=0$. We approximate the neutron escape time by the light-crossing time of a sphere of volume $V$, so that $t_{n,\rm esc}=(3V/4\pi)^{1/3}/c$ and $\Gamma_{n,\rm esc}=1/t_{n,\rm esc}$. Thus, charged and neutral nucleons have different residence times, which affect the competition among particle acceleration, interactions, and escape.

In Eq.~\eqref{eq:transport}, the index $r$ runs over photomeson production, inelastic nucleon--gas interactions, and beta decay of neutrons and antineutrons. $\Gamma_a^r$ is the removal rate and $K^r_{a\leftarrow b}$ is the differential production rate of species $a$ per incident particle of species $b$, with units $\mathrm{s^{-1}\,GeV^{-1}}$. The decay rate of neutrons is $m_n c^2/(E\tau_n)$, where $\tau_n$ is the rest-frame lifetime \citep{Das:2024vug,ParticleDataGroup:2022pth}. Following \citep{Zhang:2023ewt}, we use SOPHIA \citep{Mucke:1999yb} to obtain the differential stable-particle yields of photomeson production. Both the CEL and full transport calculations use the same Sibyll~2.3d rates and stable-secondary yields for inelastic $pp$ interactions at incident energies $E\geq100\unit{GeV}$ \citep{Riehn:2019jet}. 

In the CEL proton equation, we replace discrete photomeson production and high-energy inelastic $pp$ interactions with an energy drift $b_r=E\Gamma_p^r\kappa_{{\rm nb},r}$, following the standard form of the interaction rate multiplied by the mean energy lost per interaction \citep{Murase:2019vdl,Kelner:2008ke}. We evaluate $\kappa_{{\rm nb},r}$ as the mean fraction of the incident energy carried by stable nonbaryonic secondaries in the corresponding event tables. Both calculations retain the differential secondary yields when computing neutrino and electromagnetic emission. 

In the full transport calculation, each discrete interaction removes the incident nucleon from its energy bin and returns the outgoing nucleons and antinucleons to the appropriate species and energy bins. Below an incident energy of $100\unit{GeV}$, both calculations use the same continuous-loss and decay prescription for interactions of charged nucleons with the gas \citep{Kafexhiu:2014cua,Kelner:2006tc}. Low-energy neutron--gas and antineutron--gas interactions, as well as explicit low-energy antinucleon annihilation, are omitted. The reference full transport calculation for NGC~1068 adopts inclusive reinjection for nucleon--gas interactions, returning every outgoing $p,n,\bar p$, and $\bar n$ within the transport energy range. The Bethe-Heitler process is calculated using the differential response \citep{Kelner:2008ke,Klinger:2023zzv}.

For an isotropic photon bath, we obtain the photomeson transfer kernel by folding the cross section with the target photon field \citep{Zhang:2023ewt},
\begin{equation}
 K^\gamma_{a\leftarrow b}(E,E')
 = \frac{c}{2}\int_0^\infty\dd\epsilon\,n_\gamma(\epsilon)
   \int_{-1}^{1}\dd\mu\, (1-\beta_b\mu)
   \frac{\dd\sigma_{a\leftarrow b}}{\dd E}(E;E',\epsilon,\mu),
\end{equation}
where $n_\gamma$ is the differential target photon density, $\mu$ is the collision-angle cosine, $\beta_b$ is the incident nucleon speed in units of $c$, and $\dd\sigma_{a\leftarrow b}/\dd E$ is the differential cross section. In the rate convolution, we set $\beta_b\simeq1$ for relativistic parents. Replacing the differential cross section in the integrand with the total interaction cross section gives the removal rate. For nucleon--gas interactions, the rate is the gas density multiplied by the corresponding velocity-weighted cross section on cold protons.

At fixed photon luminosity and spectral shape, the photomeson interaction rate scales approximately as $R^{-2}$, whereas the characteristic ballistic crossing time of neutral nucleons scales as $R$. Consequently, the neutron production time decreases relative to the neutral crossing time as the coronal size decreases. This scaling suggests that charge exchange and subsequent neutron escape may become increasingly important in compact coronae, motivating an explicit treatment of neutral nucleon transport.

Using the same SOPHIA photomeson kernel, we compare the interaction and escape times in the $30R_{\rm S}$ corona of Ref.~\citep{Murase:2019vdl} and in Model~A. At $100\unit{TeV}$, the proton photomeson interaction times are $1.5\times10^5\unit{s}$ and $42\unit{s}$, respectively. In the former model, the neutron production time of $2.8\times10^5\unit{s}$ is longer than the direct proton escape time of $1.3\times10^5\unit{s}$, indicating that proton escape competes with neutron production. In Model~A, a $100\unit{TeV}$ proton converts to a neutron on a timescale of $78\unit{s}$, much shorter than the direct proton escape time of $2.3\times10^3\unit{s}$. For a neutron of the same energy, the photomeson conversion time back to a proton is about $81\unit{s}$, compared with a ballistic escape time of $169\unit{s}$. Frequent charge exchange therefore gives nucleons repeated opportunities to escape as neutrons, even when conversion back to protons is rapid. These timescale estimates illustrate why neutron transport can have a substantial impact on the steady-state charged nucleon population in compact coronae.

\subsection{Neutrinos and cascade photons}

We first compute the all-flavor neutrino and antineutrino emissivity from photomeson interactions by convolving the steady-state nucleon spectra with the differential production kernels
\begin{equation}
q_{\nu,p\gamma+n\gamma}(E_\nu)
  = \sum_a\int_{E_{\min}}^{E_{\max}} K_{\nu\leftarrow a}^{\gamma}(E_\nu,E)N_a(E)\,\dd E ,
\end{equation}
where the sum includes antinucleons in the full transport calculation. We add the contributions from nucleon--gas interactions and neutron and antineutron beta decay \citep{CRPropa:2022} to obtain the total emissivity $q_\nu$. For freely escaping neutrinos, the all-flavor energy flux per logarithmic energy interval is $E_\nu^2\phi_\nu=V E_\nu^2 q_\nu/(4\pi d^2)$. For the main calculations, we use the stable-secondary yields of the collision models \citep{Mucke:1999yb,Riehn:2019jet}, which include charged pion and muon decays without radiative cooling. In the tests of Section~\ref{sec:secondary-cooling}, allowing charged pions and muons to cool before decay changes the energy flux in each of the two main bands by less than $1\%$ for all three NGC~1068 models at both fixed seed injection and matched charged pressure. 

Photomeson production, nucleon--gas interactions, Bethe--Heitler pair production, and nucleon synchrotron emission \citep{Blumenthal:1970gc} supply photons and $e^\pm$ to the electromagnetic cascade. We follow the coupled electron--photon transport framework of Refs.~\citep{Murase:2017pfe,Murase:2018okz,Zhang:2023ewt,Murase:2023chr}. In both the CEL and full transport calculations, we denote by $N_e(E_e)$ the combined differential electron and positron density, by $N_\gamma(\epsilon)$ the nonthermal differential photon density, and by $Q_e^{N}$ and $Q_\gamma^{N}$ the direct electromagnetic sources from the nucleon population. With differential emission and pair-injection kernels, the steady-state equations for electrons and photons are
\begin{align}
0 &= Q_e^N(E_e)
 +\frac{\partial}{\partial E_e}\!\left[b_e(E_e)N_e(E_e)\right]
 -\frac{N_e(E_e)}{t_{\rm fall}}
 +\int\dd\epsilon'\,K_{e\leftarrow\gamma}^{\gamma\gamma}(E_e,\epsilon')N_\gamma(\epsilon'),
 \label{eq:electrons}\\
0 &= Q_\gamma^N(\epsilon)
   +\int\dd E_e\, K_{\gamma\leftarrow e}^{\rm rad}(\epsilon,E_e)N_e(E_e)
   -\Gamma_\gamma^{\rm tot}(\epsilon)N_\gamma(\epsilon),
 \label{eq:photons}
\end{align}
where $b_e$ includes synchrotron, inverse Compton, bremsstrahlung, and Coulomb losses \citep{Schlickeiser:2002pg,Gould:1975}, and $K_{\gamma\leftarrow e}^{\rm rad}$ includes photon emission by the first three radiative processes \citep{Blumenthal:1970gc,Murase:2023chr}. Both calculations treat electron inverse Compton cooling as a continuous net energy loss and use the same differential Klein--Nishina kernel for the emitted photons \citep{Blumenthal:1970gc,Murase:2023chr}. In Eq.~\eqref{eq:electrons}, external photons enter the pair-production kernel \citep{Vurm:2008ue} as targets, and collisions between two nonthermal photons are counted once in the pair source. 

We define the total effective photon removal rate as
\begin{equation}
\Gamma_\gamma^{\rm tot}
 =t_{\gamma,\rm esc}^{-1}+\Gamma_{\gamma\gamma}
   +\Gamma_{\rm SSA}+\Gamma_{\rm matter}+\Gamma_{\rm IC,seed}.
\end{equation}
The five terms describe photon escape, photon--photon pair production, synchrotron self-absorption, attenuation by cold matter, and the removal of nonthermal seed photons by inverse Compton scattering, respectively. Photon--photon pair production and synchrotron self-absorption are evaluated using the expressions in \citep{Vurm:2008ue}. Photon--photon pair production and inverse Compton scattering use the sum of the external and nonthermal photon fields. The cold-matter term includes two processes. For Compton scattering on cold electrons, we weight the differential Klein--Nishina cross section by the fraction of photon energy transferred to the electron \citep{Murase:2014bfa}. The resulting energy loss is treated as effective attenuation in the incident photon energy bin \citep{Murase:2018okz,Murase:2023chr}. For Bethe--Heitler pair production on cold protons, we use the total cross section \citep{1992ApJ...400..181C} and omit the resulting electron--positron pairs from the cascade source terms. For inverse Compton scattering, we compute the seed-photon removal rate from the same differential Klein--Nishina kernel used for photon emission \citep{Blumenthal:1970gc,Vurm:2008ue}.

Let $\mathcal{N}_{\gamma,i}$ denote the number density of nonthermal photons in energy bin $i$. The spectral energy distribution of escaping cascade photons is 
\begin{equation}
E_{\gamma,i}^2\phi_\gamma^{\rm cas} =
\frac{V}{4\pi d^2 t_{\gamma,\rm esc}}
\frac{E_{\gamma,i}\mathcal{N}_{\gamma,i}}{\Delta\ln E_{\gamma,i}}.
\label{eq:gamma}
\end{equation}
We take the same light-crossing time for photons and neutral nucleons. The predicted cascade spectrum excludes direct thermal emission from the disk and corona and emission from the host galaxy. The photon propagation beyond the corona is not considered here. For each messenger, we define the band-integrated energy flux as $F(E_1,E_2)=\int_{E_1}^{E_2}E^2\phi(E)\,\dd\ln E$. Unless otherwise stated, we compare each flux with its CEL value in the same band, using consistent energy units.

In the full transport calculation, we iterate the coupled nucleon, electron, and photon equations to a steady state. At each iteration, we compute the interaction coefficients using the external photon field and the current cascade spectrum. We evaluate synchrotron self-absorption and the removal of nonthermal inverse Compton seeds from the current electron population. Holding these coefficients fixed, we solve the block linear system for the nucleon populations and the electron--photon cascade they produce. The updated cascade photons are then included in the interaction target for the next
iteration.  We repeat this cycle until convergence and verify the residuals of the steady-state equations. The CEL and full transport calculations each use their own converged cascade in the target field. The controls in Section~\ref{sec:controls} freeze the converged CEL total field, whereas the fixed-field comparison in Section~\ref{sec:af-comparison} uses the external fields prescribed by \citep{Ambrosone:2026sgi} alone.

\section{Neutron transport and multimessenger emission}
\label{sec:results}

\subsection{Controlled tests of neutron return and escape}
\label{sec:controls}

\begin{figure}[!htbp]
\centering
\includegraphics[width=0.9\linewidth]{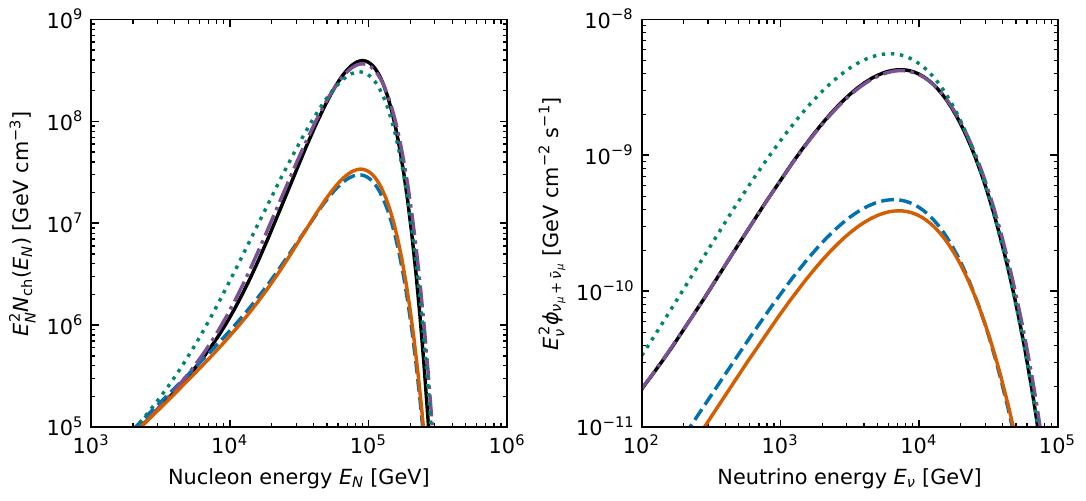}
\caption{Charged nucleon energy density per logarithmic energy interval (left) and the corresponding $\nu_\mu+\bar\nu_\mu$ spectrum (right) at the same seed injection rate. The solid black and dashed blue lines represent the self-consistent CEL and full transport calculations, respectively. The three controlled tests use the same fixed CEL photon field. The violet dash-dotted and orange solid lines show immediate return fractions of $f_{\rm ret}=1$ and $f_{\rm ret}=0.6$, respectively. The green dotted line shows explicit neutron transport with neutron escape switched off.}
\label{fig:controls}
\end{figure}

Figure~\ref{fig:controls} compares the self-consistent CEL and full transport calculations at the same seed injection rate. We show the $\nu_\mu+\bar{\nu}_\mu$ flux at Earth assuming a flavor ratio of $1:1:1$. Both the charged nucleon peak and the neutrino peak are lower in the full transport calculation. To investigate the origin of this suppression, we test the effects of discrete energy redistribution in photomeson interactions and of neutron escape separately.

We first introduce a reduced model with a single effective charged population, $N_{\rm ch}$. To isolate transport effects, we hold the total photon field fixed at the converged CEL solution, including both external and cascade photons. Each photomeson collision removes the incident charged nucleon from its energy bin, and the charged products are reinjected at their outgoing energies. We further assume that a fraction $f_{\rm ret}$ of the neutral products returns immediately to the charged population at their production energies. The steady-state equation for $N_{\rm ch}$ is
\begin{align}
0={}&Q_p(E)+\mathcal{L}_{\rm ch}[N_{\rm ch}](E)
      -\Gamma_{p\gamma}(E)N_{\rm ch}(E) \notag\\
 &+\int_{E_{\min}}^{E_{\max}}\!\dd E'\,
 \left[K^\gamma_{{\rm ch}\leftarrow p}(E,E')
       +f_{\rm ret}K^\gamma_{{\rm neut}\leftarrow p}(E,E')\right]
 N_{\rm ch}(E'),
\label{eq:neutron-return-control}
\end{align}
where the kernels $K^\gamma_{{\rm ch}\leftarrow p}$ and $K^\gamma_{{\rm neut}\leftarrow p}$ sum the contributions from charged ($p+\bar p$) and neutral ($n+\bar n$) products, respectively. The operator $\mathcal{L}_{\rm ch}$ contains the energy transport and escape terms for the effective charged population, including stochastic acceleration, and continuous losses due to inelastic $pp$ interactions, Bethe-Heitler interactions, and synchrotron radiation. The photomeson drift term is included only in the CEL reference. The equation is solved for $N_{\rm ch}$ on the uniform logarithmic energy grid, without evolving a separate neutron population.

We first set $f_{\rm ret}=1$, corresponding to the immediate return of all neutral products to the charged population. This limit removes nucleon losses through neutral escape, while retaining the discrete energy redistribution in individual photomeson interactions. The resulting charged nucleon and neutrino peak heights are only about $7\%$ and $2\%$ lower, respectively, than those of the CEL reference. This indicates that, near the spectral peaks of the benchmark model, discrete energy redistribution alone produces only modest deviations from the CEL result when neutral products are efficiently returned to the charged population.

For the fixed photon field, we estimate that about $58\%$ of the neutrons produced by $100\unit{TeV}$ protons return to the charged population before escaping. For each neutron photomeson interaction, we estimate the probability of conversion to a proton from the proton fraction of the outgoing $p+n$ yield. We allow for repeated interactions until the neutron escapes or returns to the charged population through charge exchange or beta decay. As a simplifying approximation, we use this single-energy estimate to set $f_{\rm ret}=0.6$ at all energies in the immediate-return test. With this choice, the charged nucleon and neutrino peak heights fall to about $9.3\%$ of their respective values for $f_{\rm ret}=1$, bringing the peak suppression close to that found in the full transport calculation. In this immediate-return prescription, returning particles are reinjected at their production energies, and emission produced during neutral transport is not included. The agreement therefore indicates that the net loss of charged particles through neutral escape captures the main suppression around the spectral peaks.

As a complementary test, we compare explicit neutron transport with and without neutron escape. In both runs, we fix the photon field at the converged CEL solution, use continuous losses for charged nucleons interacting with the gas, and omit neutron--gas and antineutron--gas interactions. Neutrons retained in the corona can convert back into protons through photomeson interactions or beta decay and can produce additional secondaries. Switching off neutron escape raises the charged nucleon peak from 0.066 to 0.78 and the neutrino peak from 0.098 to 1.31, in units of the respective CEL peak heights. The finite-escape control is omitted from Figure~\ref{fig:controls} for clarity.

We apply the same immediate-return control to Models~B and~C at their reference seed injection rates. For each model, we use its converged CEL photon field and estimate the probability that a neutron produced by a $100\unit{TeV}$ proton returns to the charged population before escaping. We take these probabilities as effective return fractions, obtaining $f_{\rm ret}=0.57$ and $0.31$ for Models~B and~C, respectively. The immediate-return tests give neutrino peak heights of $0.95$ and $1.13$ times the corresponding full transport values for Models~B and~C, respectively. The corresponding $1.5$--$15\unit{TeV}$ energy flux ratios are $0.95$ and $1.14$.

These fixed-field tests identify neutron escape as the main cause of charged nucleon depletion near the spectral peak in Model~A. When neutral products return efficiently, discrete energy redistribution in photomeson interactions has only a modest effect on the peak height.

\FloatBarrier
\subsection{Normalization of nucleon populations and multimessenger emission}
\label{sec:normalization}

In this subsection, we examine how the normalization prescription affects the predicted nucleon populations and multimessenger emission. We compare CEL and full transport at the same seed injection power, $L_{\rm seed}=f_{\rm inj,0}L_X$, where $L_X$ is the intrinsic 2--10~keV X-ray luminosity. Then we adjust the seed injection rate in the full transport calculation to match the charged pressure of the CEL solution.

For each normalization, we solve the nucleon transport and electromagnetic cascade equations jointly, adding the converged nonthermal photon field to the external photon field to obtain the interaction target. For a set of species $S$, we define the pressure associated with their energy density in the isotropic, relativistic limit as
\begin{equation}
P_S=\frac{1}{3}\sum_{a\in S}\int_{E_{\min}}^{E_{\max}}
 E\,N_a(E)\,\dd E,
\label{eq:pressure}
\end{equation}
with $E_{\min}=2\unit{GeV}$ and $E_{\max}=10^{9}\unit{GeV}$. In the main pressure comparison, we match the charged pressure $\Pch=P_{\{p,\bar p\}}$ to the CEL proton pressure $P_{\rm CEL}$. At each iteration, the trial populations and seed injection rate are rescaled by $P_{\rm CEL}/\widetilde P_{\rm ch}$, where $\widetilde P_{\rm ch}$ is the trial charged pressure. We then update the target field because changing the seed injection rate also changes the cascade photon density. As an additional test, we match the total nucleon pressure $\Pnuc=P_{\{p,\bar p,n,\bar n\}}$ to $P_{\rm CEL}$. We do not track the angular distribution of neutrons and use $\Pnuc$ only to constrain the total nucleon energy density in the isotropic approximation.

\begin{table}[!htb]
\centering
\caption{Seed injection, pressure fractions, and energy flux ratios for Model~A. The last two columns give the neutrino and cascade photon energy fluxes relative to CEL over $1.5$--$15\unit{TeV}$ and $0.1$--$100\unit{MeV}$, respectively.}
\label{tab:radiation}
\small
\begin{tabular}{@{}lccccc@{}}
\toprule
Transport & $f_{\rm inj}/f_{\rm inj,0}$ & $\Pch/\Pth$ (\%) & $\Pnuc/\Pth$ (\%)
 & $F_\nu/F_{\nu,\rm CEL}$ & $F_\gamma/F_{\gamma,\rm CEL}$\\
\midrule
CEL & 1 & 1.54 & 1.54 & 1 & 1 \\
Full transport, fixed seed injection & 1  & 0.14 & 0.22 & 0.11 & 0.09\\
Full transport, matched $\Pch$ & 10.8 & 1.54 & 2.34 & 1.24 & 0.91\\
Full transport, matched $\Pnuc$ & 7.09 & 1.02 & 1.54 & 0.82 & 0.62\\
\bottomrule
\end{tabular}
\end{table}

\begin{figure}[!htbp]
\centering
\includegraphics[width=0.9\linewidth]{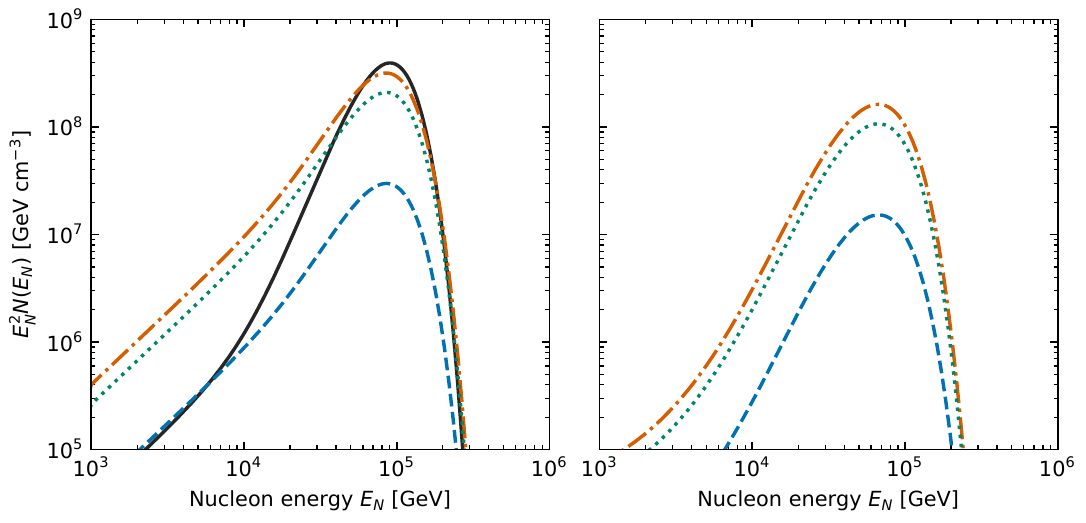}
\caption{Energy densities per logarithmic energy interval for $p+\bar p$ (left) and $n+\bar n$ (right). The black solid line shows the CEL proton spectrum. It appears only in the left panel because the CEL calculation does not track neutrons separately. The blue dashed, orange dash-dotted, and green dotted lines represent the full transport calculations at fixed seed injection, matched charged pressure, and matched total nucleon pressure, respectively.}
\label{fig:nucleons}
\end{figure}

Table~\ref{tab:radiation} summarizes the normalization factors. At the reference seed injection rate, the charged pressure in the full transport calculation is only $0.14\%$ of the thermal pressure, compared with $1.54\%$ in the CEL solution. At $100\unit{TeV}$, the combined charged and neutral spectrum reaches only $9.9\%$ of the CEL proton spectrum. Integrated over the transport grid, the neutral energy density is $51.4\%$ of the charged energy density. The total nucleon energy density is therefore also strongly depleted. Matching the charged pressure requires increasing the reference seed injection rate by a factor of $10.8$. The integrated energy density of charged nucleons then matches the CEL value, although the spectra still differ, particularly at low energies, as shown in Figure~\ref{fig:nucleons}. Matching the total nucleon pressure instead requires a factor of $7.09$ increase over the reference seed injection rate.

\begin{figure}[!htb]
\centering
\includegraphics[width=1.\linewidth]{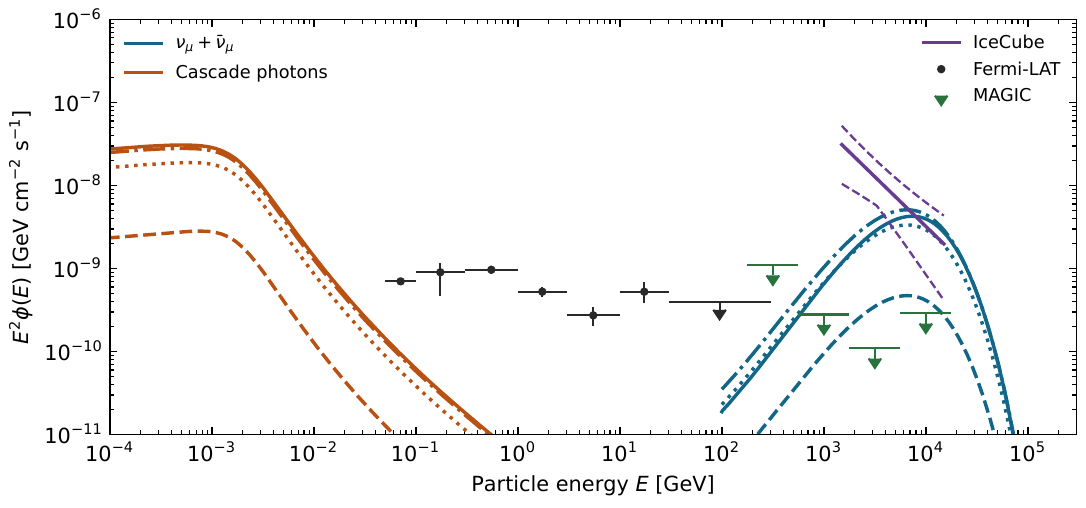}
\caption{The $\nu_\mu+\bar\nu_\mu$ (blue) and cascade photon (orange) spectra of NGC~1068. The solid lines show the CEL reference. Dashed, dash-dotted, and dotted lines show full transport at fixed seed injection, matched charged pressure, and matched total nucleon pressure, respectively. The IceCube best-fit neutrino spectrum and confidence envelope \citep{IceCube:2022der}, the \textit{Fermi}-LAT flux measurements and upper limits \citep{Fermi-LAT:2019yla,Ballet:2020hze}, and the MAGIC upper limits \citep{Acciari:2019raw} are shown for comparison.}
\label{fig:multimessenger}
\end{figure}

Figure~\ref{fig:multimessenger} shows how the changes in the nucleon spectra affect the neutrino and cascade photon emission. For comparison, we also include the IceCube $\nu_\mu+\bar{\nu}_\mu$ best-fit power law and its published $95\%$ envelope over $1.5$--$15\unit{TeV}$ \citep{IceCube:2022der}, together with the \textit{Fermi}-LAT 4FGL-DR2 flux measurements and upper limits \citep{Fermi-LAT:2019yla,Ballet:2020hze} and the MAGIC upper limits \citep{Acciari:2019raw}.

At the reference seed injection rate, the neutrino energy flux integrated over $1.5$--$15\unit{TeV}$ is only $0.11$ times the CEL value. When the charged pressure is matched, the band-integrated flux becomes $1.24$ times the CEL result. This recovery reflects the increase in seed injection rate required to compensate for the depletion of the charged population. At matched charged pressure, the ratio of the neutrino flux in full transport to that in CEL is $1.37$ at $3\unit{TeV}$ and nearly unity at $30\unit{TeV}$. At matched total nucleon pressure, the neutrino band flux is $0.82$ times the CEL value. This reflects the different partition of the normalized nucleon energy between charged and neutral components and the resulting changes in the parent nucleon spectra. In both pressure-normalized solutions, photomeson interactions of charged and neutral nucleons account for about $98.4\%$ of the neutrino flux at its peak, and nucleon--gas interactions contribute about $1.6\%$. The contribution from neutron beta decay is negligible.

The cascade photon emission shows the same overall response to the normalization, with a spectral peak below $1\unit{MeV}$. The $0.1$--$100\unit{MeV}$ cascade photon energy flux is $0.09$, $0.91$, and $0.62$ times the CEL value at fixed seed injection, matched charged pressure, and matched total nucleon pressure, respectively. At matched charged pressure, the cascade photon energy flux is $9\%$ below the CEL prediction, whereas the neutrino energy flux is $24\%$ above it.

These results show that neutron escape strongly suppresses both signals at fixed seed injection for Model~A. Increasing the seed injection rate to match the charged pressure brings the band-integrated fluxes close to the CEL values, even though the nucleon spectra and composition differ. Given current observational uncertainties, the residual spectral differences between the CEL and full transport predictions at the matched charged pressure are unlikely to be distinguishable.

\FloatBarrier

\FloatBarrier

\section{Discussion}
\label{sec:discussion}

In this section, we examine how the agreement found for Model~A in Section~\ref{sec:normalization} depends on coronal conditions, secondary cooling, and nucleon reinjection. We also compare our results with previous work and test the role of cascade feedback.

\subsection{Other coronal models}

Models~A, B, and C probe different balances among acceleration, interactions, and escape. Model~B retains the geometry, plasma $\beta$, and turbulence index of Model~A, but its larger $\eta_{\rm tur}$ slows stochastic acceleration and increases spatial diffusion in the adopted prescription \citep{Stawarz:2008sp,Murase:2019vdl,Murase:2026hrz}. Model~C combines a larger corona with stronger magnetization and the hard-sphere diffusion limit \citep{Stawarz:2008sp,Murase:2026hrz}. These changes affect the target densities, residence times, and competition between acceleration and energy losses.

For each model, we match the charged pressure to that of its own CEL solution and list the corresponding seed injection factor $f_{\rm inj}/f_{\rm inj,0}$ in Table~\ref{tab:coronal-conditions}. From Model~A to Model~C, the required seed injection factor falls from $10.8$ to $2.92$. Although Model~C requires the smallest adjustment, its neutrino and cascade photon energy fluxes are $29\%$ and $35\%$ below their respective CEL values.

\begin{table}[!htbp]
\centering
\caption{Seed injection factors and energy flux ratios for the three NGC~1068 models. Each full transport calculation matches the charged pressure of its own CEL solution. The neutrino band is 1.5--15~TeV and the cascade photon band is 0.1--100~MeV.}
\label{tab:coronal-conditions}
\small
\begin{tabular}{@{}lccc@{}}
\toprule
Model & $f_{\rm inj}/f_{\rm inj,0}$ & $F_\nu/F_{\nu,\rm CEL}$ & $F_\gamma/F_{\gamma,\rm CEL}$\\
\midrule
A & 10.8 & 1.24 & 0.91\\
B & 6.58 & 1.11 & 0.88\\
C & 2.92 & 0.71 & 0.65\\
\bottomrule
\end{tabular}
\end{table}

Matching the charged pressure fixes the total energy density of the charged nucleons. The flux in each band also depends on the fraction of that energy carried by the parent particles that contribute to that band, the contribution of neutral nucleons, and the reprocessing of electromagnetic secondaries. Models~A and~C differ in several parameters, so their comparison measures the combined effect of these changes.

\subsection{Meson and muon cooling}
\label{sec:secondary-cooling}

The spectra presented in Section~\ref{sec:normalization} employ decay yields that neglect radiative cooling of charged pions and muons. For a given relativistic particle species, the synchrotron loss time decreases with energy as $t_{\rm syn}\propto B^{-2}E^{-1}$ \citep{Blumenthal:1970gc}, whereas the time-dilated decay time increases as $t_{\rm dec}\propto E$. Cooling can therefore become increasingly important at high energies and in stronger magnetic fields \citep{Rachen:1998fd,Kashti:2005qa,Ambrosone:2026sgi}. We repeat the full transport calculations for Models~A--C with inclusive reinjection, allowing charged pions and muons to cool by synchrotron emission before decay. Their synchrotron photons are added to the cascade. At each iteration, we correct the electron and neutrino yields using ratios computed with and without cooling for the same samples of parent events. We compare each solution with its uncooled counterpart at the same normalization.

Across the three models and both normalizations, cooling reduces the 1.5--15 TeV neutrino energy flux by at most 0.51\% and increases the 0.1--100 MeV cascade energy flux by at most 0.08\%. Both maximum changes occur in Model C. The effect on the higher-energy neutrino band is more pronounced. In the 15--300~TeV band, the energy flux decreases by 2.5\%, 2.4\%, and 17.7\% in Models A, B, and C, respectively. The fractional changes in the 15--300~TeV band agree to the quoted precision for fixed seed injection and matched charged pressure.
The field in Model~C is $5.48\times10^4\unit{G}$, three times as strong as in Models~A and~B. At a given energy, a particle of the same species therefore cools nine times faster. In Model~C, the synchrotron loss time equals the decay time at about $108\unit{TeV}$ for muons and $2.0\unit{PeV}$ for charged pions. This makes muon cooling particularly relevant to neutrino production in the higher-energy band. The much higher critical energy for charged pions makes their cooling less important over the same parent-energy range.

For the three NGC~1068 models, the uncooled decay yields are adequate for the 1.5--15~TeV neutrino and 0.1--100~MeV cascade bands. At higher neutrino energies, muon cooling in particular can become important in strongly magnetized coronae.

\subsection{Dependence on nucleon reinjection prescriptions}
\label{sec:reinjection-prescriptions}

In this subsection, we compare two prescriptions for reinjecting nucleons produced in nucleon--gas interactions at incident energies $E_N\geq100\unit{GeV}$. For leading-nucleon reinjection, we first select outgoing nucleons with the same baryon-number sign as the incident particle. Of these, we retain only the one with the highest laboratory-frame energy. This treatment differs from that of \citep{Ambrosone:2026sgi}, which retains the forward-going proton or neutron with the largest light-cone fraction. Inclusive reinjection returns all outgoing $p,n,\bar p$, and $\bar n$ within the applicable outgoing energy range. It therefore assumes that even low-energy secondary charged nucleons can immediately enter the population subject to stochastic acceleration. Coulomb relaxation and stochastic acceleration can compete at low particle energies in a corona \citep{DiMatteo:1997cy,Murase:2019vdl}. The contribution of low-energy secondaries thus depends on how efficiently they enter the acceleration process. For both prescriptions, we use the same Sibyll~2.3d events, collision rates, and emission yields \citep{Riehn:2019jet}. In each case, we solve for the cascade and update the photon field self-consistently.

For NGC~1068, both prescriptions yield steady solutions in all three models. Antiprotons contribute less than $0.04\%$ of the charged nucleon energy density with leading-nucleon reinjection and $5.0$--$5.3\%$ with inclusive reinjection. At the same seed injection rate, inclusive reinjection increases the neutrino peak heights by about $14\%$ in all three models, with similar increases in the MeV cascade photon band. When the charged pressure is matched, however, the differences are at most $0.29\%$ for the neutrino peak heights and $0.35\%$ for the cascade-photon band fluxes. At a given charged pressure, leading-nucleon reinjection requires a higher seed injection rate than inclusive reinjection. This adjustment largely compensates for the difference in the supply of secondary nucleons.

The sensitivity to inclusive reinjection varies across the source-model combinations considered in Appendix~\ref{app:survey}. To characterize the competition between nucleon--gas interactions and escape, we define the timescale for inelastic $pp$ interactions as
\begin{equation}
t_{pp}^{-1}(E_p)=n_{\rm gas}\,\sigma_{pp}^{\rm inel}(E_p)\,v_p(E_p),
\end{equation}
where $n_{\rm gas}$ is the target gas proton density, $\sigma_{pp}^{\rm inel}$ is the inelastic cross section, and $v_p$ is the incident proton speed. At a given proton energy, a larger $t_{\rm esc}/t_{pp}$ favors interactions before escape and can increase the supply of low-energy secondary nucleons. If these particles enter the acceleration process, they may produce further secondaries. At comparable $t_{\rm esc}/t_{pp}$, a larger $t_{\rm acc}/t_{pp}$ can weaken this feedback by making reacceleration slower relative to escape. Energy-dependent diffusive escape also affects this competition \citep{Stawarz:2008sp,Murase:2019vdl}.

For three source-model combinations with large $t_{\rm esc}/t_{pp}$ in Appendix~\ref{app:survey}, we do not find a nonnegative steady-state solution with the original inclusive reinjection prescription from the initial conditions tested. We obtain steady solutions by retaining the leading nucleon from each nucleon--gas interaction and imposing a minimum outgoing energy on the other nucleons returned to transport. At fixed seed injection, inclusive reinjection gives a higher neutrino peak height than leading-nucleon reinjection in all 24 cases that converge with the original prescription and in all three cases with the modified prescription. At matched charged pressure, the inclusive-to-leading peak-height ratios are within 3\% of unity in all these cases.

\FloatBarrier
\subsection{Comparison with previous calculations and cascade photon feedback}
\label{sec:af-comparison}

As an additional comparison with recent work, we apply our transport calculations to the turbulent-corona benchmark of Ref.~\citep{Ambrosone:2026sgi}, adopting the same coronal parameters, seed spectrum, acceleration and escape times, and two prescribed photon fields. Scenario~I combines coronal X-rays with optical and ultraviolet disk photons, whereas Scenario~II includes the coronal X-ray spectrum alone. Using the transport equations and secondary yields of Section~\ref{sec:method}, we first compare CEL and coupled nucleon transport with only the prescribed external field as the target. We then repeat the comparison, adding each calculation's own cascade photons to its target field self-consistently. In each case, we adjust the seed injection rate to match the steady proton energy density adopted by Ref.~\citep{Ambrosone:2026sgi}, $u_p=0.25u_{B,\mathrm{tur}}$, where $u_{B,\mathrm{tur}}$ is the turbulent magnetic energy density.

\begin{figure}[!htb]
\centering
\includegraphics[width=\linewidth]{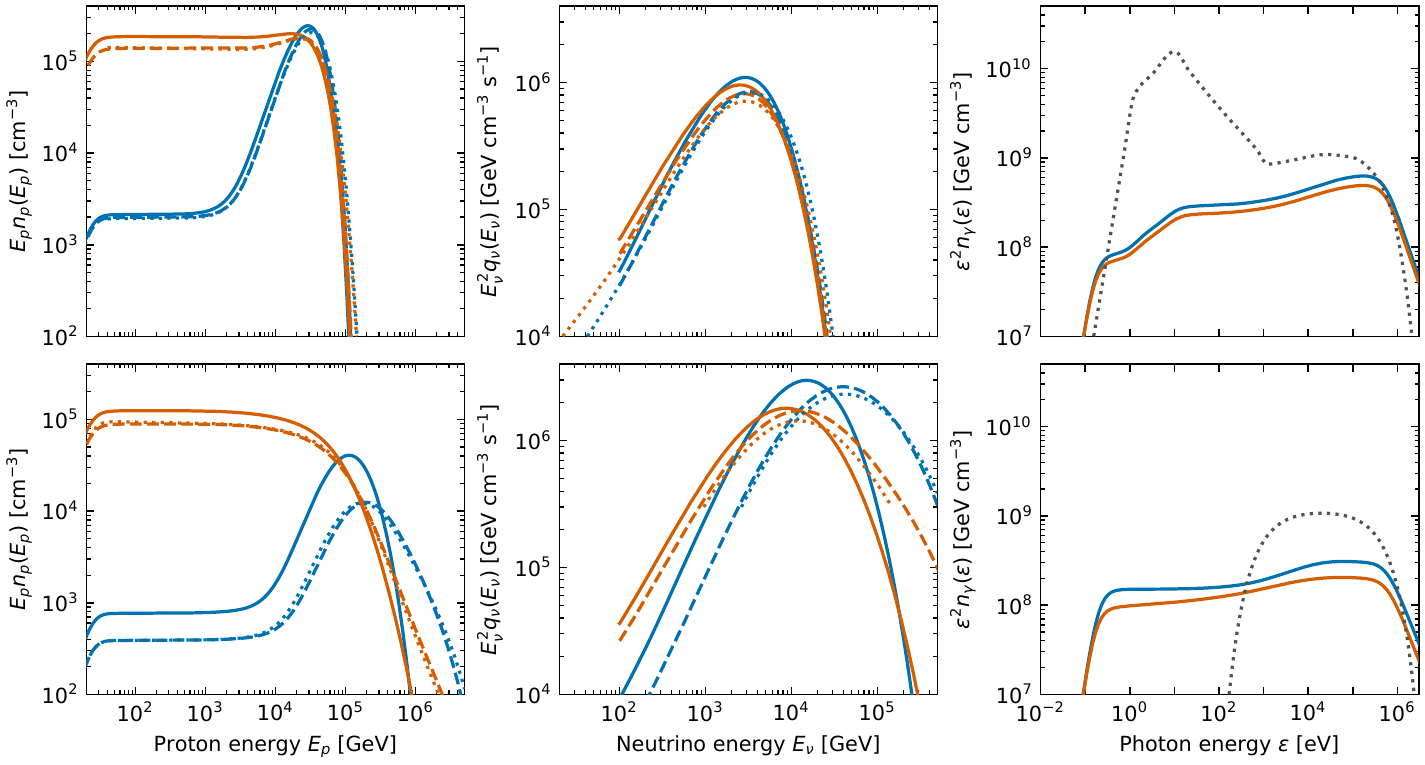}
\caption{Spectra at fixed steady-state proton energy density for Scenarios~I (top) and II (bottom) of Ref.~\citep{Ambrosone:2026sgi}. The columns show the proton spectrum, the all-flavor neutrino spectrum, and the low-energy photon field. Blue and orange lines denote CEL and coupled nucleon transport, respectively. In the left and middle columns, the dotted lines denote the results of \citep{Ambrosone:2026sgi}, the dashed lines denote our fixed-field calculations, and the solid lines include cascade feedback. In the right column, gray shows the prescribed photon field and the solid lines show the cascade components.}
\label{fig:af-comparison}
\end{figure}

With the prescribed photon field held fixed, our proton and neutrino spectra show broad agreement with those of Ref.~\citep{Ambrosone:2026sgi}. In Scenario~II, the ratio of the neutrino luminosity in coupled nucleon transport to that in CEL, integrated over $3$--$148\unit{TeV}$, is $0.69$ in our calculation. We estimate a ratio of about $0.64$ from the curves in their Figure~5 over the same energy range. Switching from CEL to coupled transport shifts the neutrino peak from about $39$ to $13\unit{TeV}$ in our calculation and from about $43$ to $13\unit{TeV}$ in theirs.

We next examine why the required increase in seed injection is much larger in the fixed-field Scenario~II benchmark of Ref.~\citep{Ambrosone:2026sgi} than in Model~A. At $100\unit{TeV}$, the acceleration and escape times of Model A are $186\unit{s}$ and $2.32\times10^3\unit{s}$, respectively. The corresponding times in the turbulent-corona benchmark of Ref.~\citep{Ambrosone:2026sgi} are $1.65\times10^3\unit{s}$ and $5.45\times10^4\unit{s}$, respectively. Replacing only the charged nucleon escape law in Scenario~II with that of Model~A reduces the ratio of the seed injection rate in coupled nucleon transport to that in CEL from about $192$ to $8$ at the same proton energy density. The required enhancement in seed injection is therefore sensitive to the charged nucleon escape law.

Soft disk and coronal photons provide targets for energy losses of relativistic nucleons, including proton Bethe-Heitler pair production \citep{Kelner:2008ke,Murase:2019vdl,Fiorillo:2023dts}. The importance of cascade feedback therefore depends strongly on the existing soft photon field. In Scenario~II, the prescribed field contains only coronal X-rays. Allowing the cascade photons to contribute to the target field supplies additional soft photons, as shown in the bottom-right panel of Figure~\ref{fig:af-comparison}. For $100\unit{TeV}$ protons in the full transport calculation, adding cascade photons increases the Bethe--Heitler energy-loss rate by a factor of about $8.5$ and also changes the photomeson interaction rate. The neutrino peak shifts from about $39$ to $15.3\unit{TeV}$ in CEL and from about $13$ to $8.6\unit{TeV}$ in coupled transport. The relatively strong feedback in this scenario is associated with the low-energy cutoff of the prescribed photon field. The cascade supplies soft photons at energies relevant to proton cooling.

By contrast, in Scenario~I, optical and ultraviolet photons from the disk already dominate the target field at the relevant energies, as shown in the top right panel of Figure~\ref{fig:af-comparison}. Adding cascade photons increases the Bethe--Heitler energy-loss rate of $100\unit{TeV}$ protons by only about $3\%$ in the full transport calculation and shifts the neutrino peaks much less than in Scenario~II. The strength of the feedback thus depends on the relative contributions of external and cascade photons at the energies that govern proton cooling.

\FloatBarrier

\section{Conclusion}
\label{sec:conclusion}

In this work, we investigate how coupled nucleon transport affects multimessenger emission in compact Seyfert coronae, using NGC~1068 as a benchmark. In fixed-field tests for Model~A, returning all neutral products immediately to the charged population leaves the charged nucleon peak only $7\%$ below the CEL value. An assumed return fraction of $0.6$ nearly reproduces the suppression found in the full transport calculation. Suppressing neutron escape also restores much of the charged nucleon peak. These tests identify neutral escape as the dominant cause of charged nucleon depletion near the spectral peak in the full transport calculation, rather than discrete energy redistribution alone.

The predicted radiation depends strongly on the adopted CR normalization. At fixed seed injection in our fiducial NGC~1068 model, the TeV neutrino and MeV cascade photon energy fluxes from full transport are about an order of magnitude below the CEL predictions. Matching the charged pressure requires a 10.8-fold increase in the seed injection rate. The resulting neutrino energy flux is $24\%$ above the CEL prediction, and the cascade photon energy flux is $9\%$ below it.

At matched charged pressure, the two transport prescriptions yield broadly similar multimessenger spectra for the fiducial model. Given the uncertainties in current observations and coronal parameters, their differences are unlikely to be distinguishable. Across the other coronal models and nine additional Seyfert galaxies, matching the charged pressure generally improves the agreement between CEL and full transport, although the remaining differences depend on the source and energy band. Matching the charged pressure also substantially reduces the sensitivity of the predicted emission to the nucleon reinjection prescription. Thus, the CEL approximation remains useful for estimating multimessenger emission at matched charged pressure, while full nucleon transport provides a complete description of the underlying particle populations and the seed injection rate required to sustain that pressure.

Finally, we find that feedback from cascade photons may substantially modify the proton and neutrino spectra when external soft photons are scarce at the energies relevant to proton cooling. This effect is much weaker when a strong optical and ultraviolet photon field from the accretion disk is present.

\section*{Acknowledgments}

The author would like to thank Xiao-Jun Bi for helpful discussions. The author used large language models and AI agents to assist with the analysis, code development, and manuscript preparation. The author directed the study and takes full responsibility for the content of this paper.

\appendix
\setcounter{figure}{0}
\renewcommand{\thefigure}{A\arabic{figure}}
\renewcommand{\theHfigure}{appendix.\arabic{figure}}

\section{Multimessenger fluxes from other Seyfert galaxies}
\label{app:survey}

To assess whether the results obtained for NGC~1068 depend sensitively on its particular coronal conditions, we extend the analysis to nine additional Seyfert galaxies from the sample of potential neutrino sources \citep{Mukhopadhyay:2026fgf}. They span a range of black hole masses, external photon fields, and coronal sizes. For each source and coronal model, we compare full transport at fixed seed injection and at matched charged pressure with the corresponding CEL solution. For Models A and B, we adopt $R=3R_{\rm S}$ for $\lambda_{\rm Edd}\geq 0.3$ and $R=10R_{\rm S}$ otherwise, where $\lambda_{\rm Edd}=L_{\rm bol}/L_{\rm Edd}$. For Model C, we use $R=10R_{\rm S}$ for all nine sources. The radiative cooling of charged pions and muons before decay is neglected in this survey. Cooling may affect the high-energy neutrino spectrum when the parent muons approach the energy at which their synchrotron loss and decay times are equal.

\begin{table}[!htbp]
\centering
\caption{Ratios of energy fluxes from full transport calculations to the corresponding CEL fluxes for nine sources in Model~A. The $\nu_{\rm L}$ and $\nu_{\rm H}$ columns give ratios of the combined neutrino and antineutrino energy fluxes integrated over 1.5--15 and 15--300~TeV, respectively. The $\gamma$ column gives the corresponding ratio for escaping cascade photons over 0.1--100~MeV. All full transport calculations use leading-nucleon reinjection for nucleon--gas interactions.}
\label{tab:survey}
\small
\begin{tabular}{@{}l@{\quad}ccc@{\quad}ccc@{}}
\toprule
& \multicolumn{3}{c}{Fixed seed injection}
    & \multicolumn{3}{c}{Matched charged pressure}\\
\cmidrule(lr){2-4}\cmidrule(lr){5-7}
Source & \makebox[3em]{$\nu_{\rm L}$} & \makebox[3em]{$\nu_{\rm H}$} & \makebox[3em]{$\gamma$}
  & \makebox[3em]{$\nu_{\rm L}$} & \makebox[3em]{$\nu_{\rm H}$} & \makebox[3em]{$\gamma$}\\
\midrule
Circinus & 0.22 & 0.19 & 0.18 & 1.02 & 0.86 & 0.82\\
NGC~4945 & 0.47 & 0.34 & 0.32 & 1.32 & 0.97 & 0.89\\
IC~4329A & 0.14 & 0.12 & 0.11 & 1.37 & 1.17 & 0.93\\
NGC~2110 & 0.25 & 0.22 & 0.20 & 1.18 & 1.00 & 0.90\\
NGC~5506 & 0.21 & 0.18 & 0.16 & 1.15 & 0.96 & 0.85\\
NGC~4151 & 0.33 & 0.22 & 0.21 & 1.46 & 0.96 & 0.89\\
UGC~3374 & 0.12 & 0.11 & 0.10 & 1.34 & 1.14 & 0.93\\
Mrk~348 & 0.13 & 0.11 & 0.10 & 1.32 & 1.11 & 0.93\\
Mrk~3 & 0.32 & 0.21 & 0.18 & 1.59 & 1.06 & 0.87\\
\bottomrule
\end{tabular}
\end{table}

\begin{figure}[!t]
\centering
\includegraphics[width=.97\linewidth]{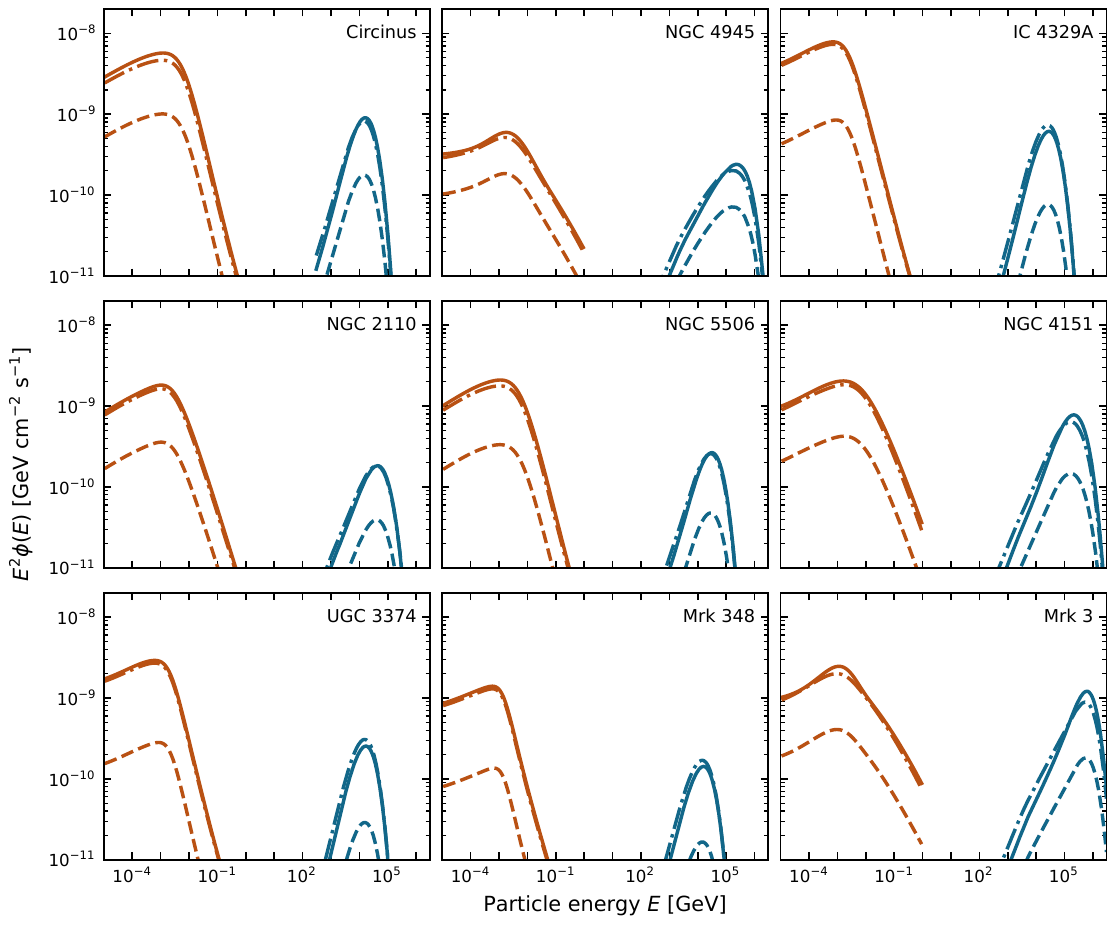}
\caption{Predicted spectra of the nine Seyfert nuclei in Model~A, using leading-nucleon reinjection. Blue denotes $\nu_\mu+\bar\nu_\mu$ and orange denotes escaping cascade photons. Solid, dashed, and dash-dotted lines show the CEL reference and the full transport calculations at fixed seed injection and matched charged pressure, respectively.}
\label{fig:survey-multimessenger}
\end{figure}

For all nine sources in Model~A, matching the charged pressure brings the flux ratios in Table~\ref{tab:survey} closer to unity in each band. The pressure-matched ratios range from $1.02$ to $1.59$ in the lower neutrino band, from $0.86$ to $1.17$ in the higher neutrino band, and from $0.82$ to $0.93$ in the cascade photon band. Figure~\ref{fig:survey-multimessenger} compares the neutrino and cascade spectra for all nine sources. Circinus nearly recovers the CEL prediction in the lower neutrino band and has the lowest pressure-matched MeV cascade flux ratio in the sample, whereas Mrk~3 shows the largest pressure-matched excess in the lower neutrino band. These differences indicate that the response to nucleon transport depends on the coronal environment and the associated parent-nucleon and target-photon distributions.

\begin{figure}[!t]
\centering
\includegraphics[width=\linewidth]{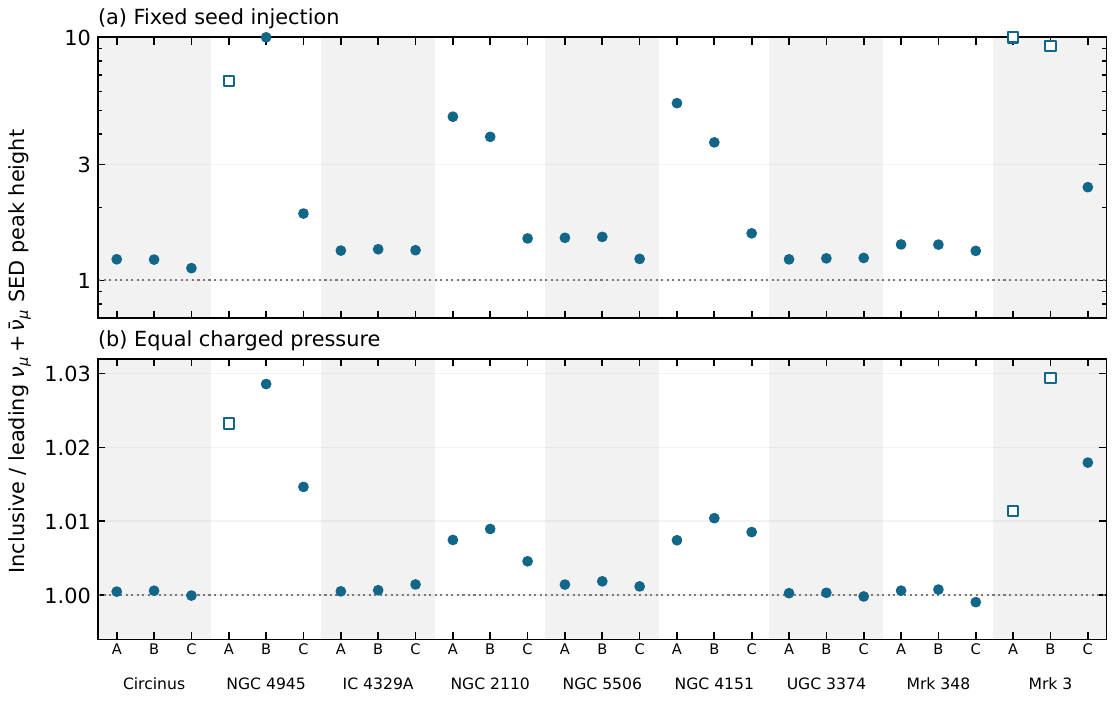}
\caption{Ratio of the $\nu_\mu+\bar\nu_\mu$ peak height with inclusive reinjection to that with leading-nucleon reinjection. The upper panel fixes the seed injection rate, and the lower panel matches the charged pressure. Circles use the original energy range. Squares show the modified inclusive-reinjection calculations. These retain the leading nucleon from each nucleon--gas interaction and impose outgoing-energy thresholds of $100$, $400$, and $200\unit{GeV}$ on the outgoing energy-bin centers of the remaining nucleons in NGC~4945 Model~A, Mrk~3 Model~A, and Mrk~3 Model~B, respectively. The fixed-seed markers on the upper border represent actual ratios of 43.3 (NGC~4945 Model~B, circle) and 10.8 (Mrk~3 Model~A, square).}
\label{fig:survey-reinjection}
\end{figure}

For the Model~A results in Table~\ref{tab:survey} and Figure~\ref{fig:survey-multimessenger}, we adopt leading-nucleon reinjection because it yields nonnegative steady-state solutions throughout the sample. Figure~\ref{fig:survey-reinjection} compares inclusive reinjection with leading-nucleon reinjection for each of the three coronal models across the nine additional sources. With the original outgoing energy range, inclusive reinjection yields converged nonnegative solutions for the same 24 of the 27 source--model combinations under both normalizations. At matched charged pressure for these converged cases, the neutrino peak-height ratios are within $3\%$ of unity, while the MeV cascade photon energy fluxes differ by at most $0.69\%$ between the two reinjection prescriptions.

At fixed seed injection, the peak-height ratios reach $43.3$ for NGC~4945 Model~B with the original energy range and $10.8$ for Mrk~3 Model~A with the modified range. Both markers are placed at the upper axis limit in Figure~\ref{fig:survey-reinjection}. In some sources, inclusive reinjection supplies many low-energy secondary nucleons. Stochastic acceleration can bring the charged secondaries to higher energies, substantially increasing the neutrino peak at fixed seed injection. When the charged pressure is matched, the seed injection rate adjusts to account for the additional supply of charged particles. Consequently, the large differences found at fixed seed injection are largely compensated, and the two reinjection prescriptions give very similar neutrino peak heights and MeV cascade-photon fluxes for the converged cases.

\begin{figure}[!htb]
\centering
\includegraphics[width=\linewidth]{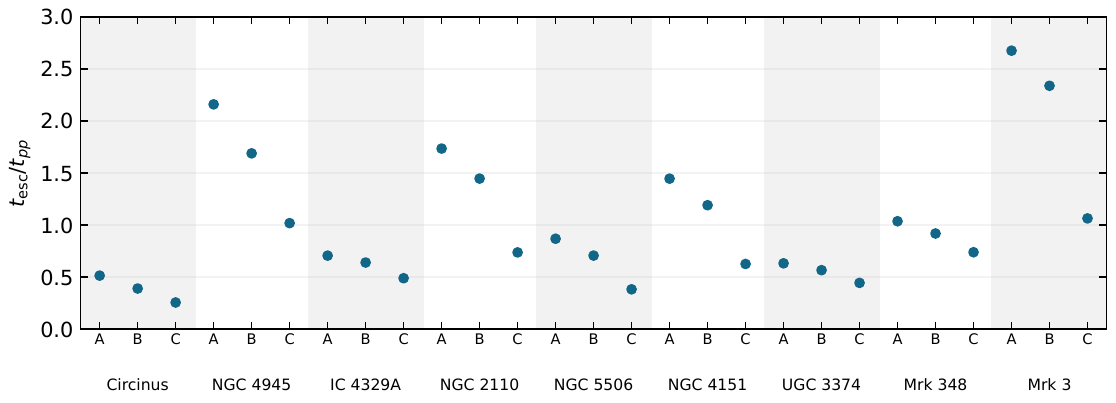}
\caption{Ratio of the charged nucleon escape time to the inelastic $pp$ interaction time, $t_{\rm esc}/t_{pp}$, at a proton energy of $1\unit{TeV}$ for each source in Models~A, B, and C.}
\label{fig:reinjection-timescales}
\end{figure}

For NGC~4945 Model~A and Mrk~3 Models~A and~B, we found no nonnegative steady solution under either normalization with the original inclusive prescription and the initial conditions tested. All three cases have relatively large $t_{\rm esc}/t_{pp}$, as shown in Figure~\ref{fig:reinjection-timescales}. A larger $t_{\rm esc}/t_{pp}$ generally allows more inelastic $pp$ interactions before escape and can increase the supply of secondary nucleons to stochastic acceleration. The resulting effect also depends on the acceleration time, characterized by $t_{\rm acc}/t_{pp}$, and on energy-dependent diffusive escape.

For these three cases, we always retain the leading nucleon. We return each additional nucleon only if the center of its outgoing energy bin meets the minimum energy threshold. We set the threshold to $100\unit{GeV}$ for NGC~4945 Model~A, $400\unit{GeV}$ for Mrk~3 Model~A, and $200\unit{GeV}$ for Mrk~3 Model~B. These thresholds test the sensitivity of the steady solutions to low-energy reinjection. Figure~\ref{fig:survey-reinjection} compares these modified inclusive-reinjection calculations with the corresponding original leading-nucleon reinjection results. At matched charged pressure for these cases, the neutrino peak-height ratios are also within $3\%$ of unity.

The nine additional sources show that the consequences of neutron transport depend on the adopted CR normalization across a range of coronal environments. At fixed seed injection, the predicted emission can be highly sensitive to the supply of secondary nucleons. Matching the charged pressure reduces this sensitivity, although the agreement with CEL still varies with source and energy band.

\FloatBarrier

\begingroup
\small
\setlength{\bibsep}{2pt}
\bibliographystyle{unsrtnat-arxiv}
\bibliography{references}
\endgroup
\end{document}